\documentclass[journal=jctcce,manuscript=article]{achemso}

\usepackage[version=3]{mhchem} 
\usepackage{amsfonts,amssymb,amsmath}
\usepackage{booktabs}

\newcommand{\br}{\mathbf{r}}
\newcommand{\bR}{\mathbf{R}}
\newcommand{\bu}{\mathbf{u}}
\newcommand{\bv}{\mathbf{v}}
\newcommand{\bw}{\mathbf{w}}
\newcommand{\be}{\mathbf{e}}
\newcommand{\bE}{\mathbf{E}}
\newcommand{\bT}{\mathbf{T}}
\newcommand{\bxi}{\boldsymbol{\xi}}
\newcommand{\bet}{\boldsymbol{\eta}}
\newcommand{\bzet}{\boldsymbol{\zeta}}
\newcommand{\bmu}{\boldsymbol{\mu}}
\newcommand{\cT}{\mathcal{T}}
\author{Filippo Lipparini}
\email{filippo.lipparini@unipi.it}
\affiliation{Dipartimento di Chimica e Chimica Industriale, Via G. Moruzzi 13, I-56124 Pisa, Italy}

\title[AMOEBA Second Derivatives]
  {Towards Polarizable QM/MM Reactivity: I) Analytical Second Derivatives for the AMOEBA Polarizable Force Field}


\begin{document}

\begin{tocentry}
\includegraphics{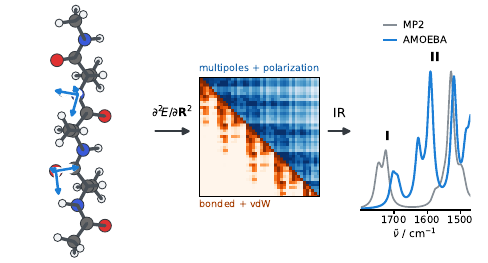}
\end{tocentry}

\begin{abstract}
Analytical second derivatives of the energy are a key ingredient for
vibrational spectroscopy, transition-state searches, and second-order
geometry optimizations, and a prerequisite for a complete treatment of
polarizable QM/MM reactivity. Here, we derive and implement, to the best of
our knowledge for the first time, the analytical Hessian of the AMOEBA
polarizable force field, including electrostatic, polarization, van der
Waals, and bonded contributions. Central to the derivation are general
expressions for the first and second derivatives of the rotation matrices
that bring AMOEBA's distributed multipoles from their local frames to the
laboratory frame. The induced dipole response is obtained from the coupled
perturbed equations, solved at a cost that never exceeds that of handling
the Hessian itself. The implementation, available in the open-source
OpenMMPol library, is validated against finite differences and against
Tinker. As an application, we compute the infrared spectrum of a small
peptide and compare it with quantum mechanical and AMBER results.
\end{abstract}

\section{Introduction}
Polarizable embedding (PE) models\cite{Warshel1976,Halgren:2001wa,Warshel:2007gr,Cieplak:2009ea,Lemkul:2016kv,Jing:2019gc,Lu_JCTC_QMDrude,Schwabe2011,Steindal_PCCP_MMPExc,DeFusco_JPCL_EFP,Kongsted_JCTC_MMPExc,Olsen_AQC_PE,List:2016ila,Cappelli_IJQC_FQOr,bondanza_2020_polarizableembeddingqm,nottoli_2021_multiscalemodelslightdriven,Nochebuena_WIRES21,Nottoli_WIREs_QMAMOEBA,Iyer2026} are a powerful tool in computational chemistry, as they allow for an accurate representation of the environment by accounting for mutual polarization effects. This is particularly important in the multiscale modeling of processes where the embedded molecule (the \emph{core}), such as a solute or a chromophore in a biological matrix, undergoes significant changes in its electron density. Examples include electronic excitations and, more generally, interactions with light, as well as major electronic and structural rearrangements such as those occurring in chemical reactions.\cite{Mennucci2026} In standard electrostatic embedding\cite{Thiel_ACIE_QMMMRev,vanderKamp:2013em,Warshel:2014fz,Rothlisberger_ChemRev,Sousa:2016dma,Morzan2018}, in fact, the interaction between the environment and the core depends only on the geometry of the system, while the electrostatic parameters describing the environment remain fixed. Polarizable embedding overcomes this limitation by allowing the charge distribution of the environment to respond not only to changes in the environment's geometry, but also to changes in the core's electron density.
Owing to their ability to account for mutual polarization effects, PE models have been extensively investigated for the calculation of spectroscopic properties, where they have proven particularly successful, with emphasis on excited-state processes in embedded systems such as energy transfer\cite{bondanza_2020_polarizableembeddingqm,nottoli_2021_multiscalemodelslightdriven}, and chiroptical properties\cite{Lipparini_JCTC_ORMoxy,Cappelli_IJQC_FQOr,Nottoli_JPCL_Camphor}.

Vibrational properties, including chiroptical ones, have also been implemented in the context of polarizable QM/MM via analytical nuclear second derivatives\cite{Cappelli_IJQC_FQOr,lipparini_2012_analyticalfirstsecond, Giovannini2016, Giovannini2017,Giovannini2019a,Dundas21}, but with an important limitation: only second derivatives with respect to the positions of the QM nuclei have been formulated and implemented, thus adopting the so-called \emph{Partial Hessian Vibrational Approximation}\cite{Besley_JCP_PHVA,Besley_JPCC_PHVA2,Head_IJQC_PHVA3,Vester24,Ghysels_JCTC_PHVA} (PHVA). The first such implementation was reported in 2012 by the present author and coworkers for a polarizable embedding model based on fluctuating charges\cite{lipparini_2012_analyticalfirstsecond} (FQ), and was subsequently extended in 2019 by Giovannini and coworkers to the FQ/F$\mu$ model\cite{giovannini_2019_polarizableqmmm,Giovannini2019a}. An implementation in the context of the induced point dipole PE model was reported in 2021 by Dundas and coworkers\cite{Dundas21}. More recently, a further independent implementation, based on the discrete interaction model and aimed at modeling plasmonic effects on vibrational spectroscopies, was reported in 2022 by Pei and coworkers\cite{Pei2022}.

To the best of our knowledge, a full analytical nuclear Hessian has never been formulated and implemented for a polarizable QM/MM method. This is due to several factors. First, such an implementation is meaningful only for a polarizable MM model capable of accurately describing a potential energy surface, rather than merely the electrostatics of the environment. In other words, it requires an accurate and extensively parametrized polarizable force field.
The embedding models employed in the existing implementations, while highly accurate in describing environmental effects on a solute or embedded molecule, were not developed as general-purpose force fields\cite{Olsen_AQC_PE,Cappelli_IJQC_FQOr,Giovannini2019}. Consequently, they were never intended to provide a complete description of the potential energy surface of the environment.
Second, such an implementation is complex and demanding, both technically and computationally, as even for a small QM subsystem the quadratic scaling of the number of Hessian elements with the total number of QM and MM of atoms makes such a calculation expensive. Moreover, displacements of the MM atoms perturb the polarization degrees of freedom and their mutual interactions, introducing additional response contributions in both the MM--MM and mixed QM--MM blocks of the Hessian. Third, the PHVA has proven adequate to model spectroscopic properties of solvated systems, as thoroughly demonstrated in recent works.\cite{Besley_JCP_PHVA,Besley_JPCC_PHVA2,Head_IJQC_PHVA3,Vester24,Ghysels_JCTC_PHVA} 

Nevertheless, a full polarizable QM/MM Hessian remains important for the study of reactivity, where coupling between the reactive subsystem and its environment may play a central role, as, for instance, in enzymatic catalysis, as well as for the study of vibrational properties in the condensed phase\cite{Cappelli_IJQC_FQOr,Tao2026,Liu2026}. In this work, the formulation and implementation of the analytical Hessian for the AMOEBA polarizable force field\cite{ponder_2010_currentstatusamoeba,ren_2011_polarizableatomicmultipolebased} is presented. Aiming at non-periodic QM/MM computations, the formulation is restricted to non periodic boundary conditions, and all electrostatic quantities are computed in the real space. An implementation of the full AMOEBA analytical Hessian has never been presented before, the implementation in Tinker\cite{Tinker} relying on finite differences of gradients for the second derivatives of the electrostatic and polarization contributions. 
This represents the first step towards the formulation and implementation of the full analytical QM/AMOEBA.\cite{Skylaris_JCTC_2,Skylaris_2017_XLBO,Skylaris_JCTC_2017,Skylaris_JCP_QMAMOEBA,Loco_JCTC_QMMD,Loco_CS_PB,bondanza_2020_polarizableembeddingqm,nottoli_2021_multiscalemodelslightdriven,nottoli_2021_enhancedsamplingqm,nottoli_2020_excitedstateborn,Nottoli_WIREs_QMAMOEBA,Mennucci2026}

The AMOEBA force field is an ideal candidate for providing a polarizable environment in reactivity studies, especially in a biological context, as it is an actively developed and widely used force field, supported by the Tinker software ecosystem\cite{ren_2011_polarizableatomicmultipolebased,Shi2013,Zhang2018,Wang2013_iAMOEBA,Laury2015_AMOEBA14,Delgado2022,Chu2018_anionic,Chu2018,Newman2024_sugars,Liu2019_AMOEBAplus,Liu2020_AMOEBAplusCF,Wu2012_Poltype,Walker2022_Poltype2}. It is extensively parametrized for a broad range of systems, from biomolecules to common solvents, and provides an accurate classical description of their potential energy surfaces. Furthermore, it has been successfully used to simulate IR spectra from molecular dynamics simulations.\cite{Thaunay2015,Kirsh2026}
The derivation of analytical derivatives for AMOEBA is, however, particularly cumbersome because of its complex multipolar electrostatics\cite{Ponder:2003uw,ponder_2010_currentstatusamoeba,Lipparini_JCTC_Dipoles}, which includes distributed atomic dipoles and quadrupoles, and the non-variational nature of its polarization energy with respect to the induced dipoles\cite{nottoli_2020_generalformulationpolarizable}. 

This paper is organized as follows. Section \ref{sec:multi} focuses on multipolar electrostatics, with particular attention to the rotation matrices used to transform atomic dipoles and quadrupoles from the local molecular frame in which they are defined as force field parameters to the laboratory frame, and to the corresponding derivatives. Section \ref{sec:Polar} deals with the polarization energy and its derivatives, including the calculation of the perturbed induced dipoles. Section \ref{sec:others} briefly recapitulates the other terms of the AMOEBA force field, section \ref{sec:impl} illustrates a few implementation details, and Section \ref{sec:numer} presents some pilot numerical results to validate the implementation.

\section{AMOEBA's electrostatic energy and its derivatives\label{sec:multi}}
In this section, we review the definition of the electrostatic energy in the AMOEBA force field and its first and second derivatives. Particular attention is given to the definition of the rotation matrices, required to transform point dipoles and quadrupoles from the local frame where they are defined as parameters to the lab frame, as this is one of the main complications of operating with distributed multipoles. The various conventions used for this purpose are illustrated, and the general strategy to compute first and second derivatives is discussed.
All the technical details, including all explicit equations, are given in the supporting information.
\subsection{Atomic distributed multipoles}
\begin{figure}
    \centering
    \includegraphics[width=\linewidth]{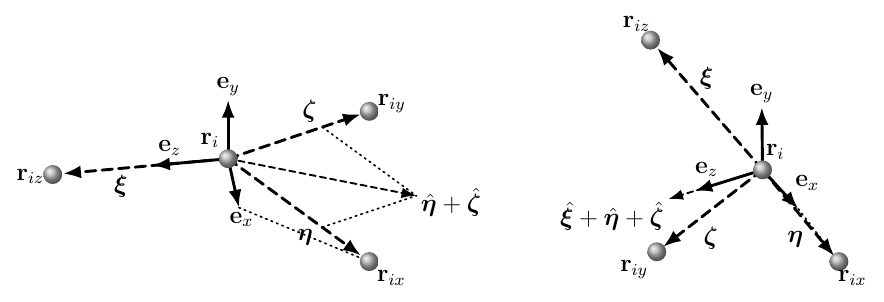}
    \caption{Z-Bisector and 3-Fold conventions}
    \label{fig:r34}
\end{figure}

The AMOEBA electrostatic energy is computed as the interaction energies between a set of distributed Cartesian multipoles\cite{ponder_2010_currentstatusamoeba} $M = \{\Theta_i^L, L=0,1,2\}_{i=1}^N$, where $L$ denotes the angular momentum of the multipole, e.g., $\Theta_i^0 = q_i, \Theta_i^1 = d_i, \Theta_i^2 = Q_i$. While monopoles are simply atomic parameters, dipoles and quadrupoles depend on the orientation, and are therefore defined in a standard molecular frame, which is defined according to one of four different conventions (see figures \ref{fig:r12} and \ref{fig:r34}) based on the position of the atom that bears the multipole and its neighbors. Therefore, dipoles and quadrupoles need to be rotated to the lab frame\cite{ponder_2010_currentstatusamoeba,Lipparini_JCTC_Dipoles} using the appropriate orthogonal rotation matrix $R_i \in \mathbb{R}^{3\times 3}$:
\begin{equation}
    \label{eq:rotpoles}
    d_i = R_i d_i^0, \quad Q_i = R_i Q_i^0 R_i^T
\end{equation}
In eq. \ref{eq:rotpoles} and whenever not required for clarity in the following, we omit the Cartesian indices of the multipoles and rotation matrices for simplicity. 
The rotation matrices are defined in terms of the coordinates of up to four atoms: the one that bears the multipole $\br_i$ and three neighbors $\br_{iz}, \br_{ix}, \br_{iy}$. In the following, we use the bold font to denote vectors and the regular one to denote their norm, e.g., $r = |\br|$. Let 
\[
\bxi = \br_{iz} - \br_i, \quad \bet = \br_{ix} - \br_i, \quad \bzet = \br_{iy} - \br_i
\]
AMOEBA introduces four different conventions to define a local molecular frame $(\be_x,\be_y,\be_z)$, that defines the rotation matrix $R_i$ as the (orthogonal) matrix with $(\be_x,\be_y,\be_z)$ as columns. Such conventions first identify two non-parallel vectors $\bu,\bv$, which define the $xz$ plane. The unit vector $\be_z$ is defined as
\begin{equation}
    \label{eq:ez}
    \be_z(\bu) = \frac{\bu}{u}
\end{equation}
An auxiliary vector $\bw$ is then obtained by orthogonalizing $\bv$ with respect to $\be_z$:
\begin{equation}
    \label{eq:wdef}
    \bw(\bv,\be_z) = \bv - (\be_z\cdot\bv)\be_z,
\end{equation}
where $\cdot$ denotes the canonical dot product in $\mathbb{R}^3$. The unit vector $\be_x$ is then defined as
\begin{equation}
    \label{eq:ex}
    \be_x(\bw) = \frac{\bw}{w}
\end{equation}
Finally, the third unit vector $\be_y$ is defined as
\begin{equation}
    \label{eq:ey}
    \be_y(\be_z,\be_x) = \be_z \times\be_x.
\end{equation}
These definitions may seem cumbersome, but they greatly facilitate the definition of the derivatives of all the aforementioned quantities. It is worth pointing out that, starting from the definition of the $\bu$ and $\bv$ vectors, only three operations are required to compute the rotation matrix, namely, normalization, orthogonalization, and the cross product.
The four conventions to define $\bu$ and $\bv$ are the following.

\begin{itemize}
    \item In the \textbf{Z-Then-X} convention (see figure \ref{fig:r12}, left panel), the $z$ direction is identified using the $iz$ atom and the $xz$ plane using the $ix$ atom. This corresponds to putting 
    \[
    \bu = \bxi,\quad \bv = \bet
    \]
    \item in the \textbf{Bisector} convention (see figure \ref{fig:r12}, right panel), given three atoms $i, iz, ix$, the $z$ direction is identified by the bisector of the angle $iz-i-ix$, and the $xz$ plane is then identified using the $ix$ atom. This corresponds to putting
    \[
    \bu = \frac{\bxi}{\xi} + \frac{\bet}{\eta}, \quad \bv = \bet
    \]
\begin{figure}
    \centering
    \includegraphics[width=\linewidth]{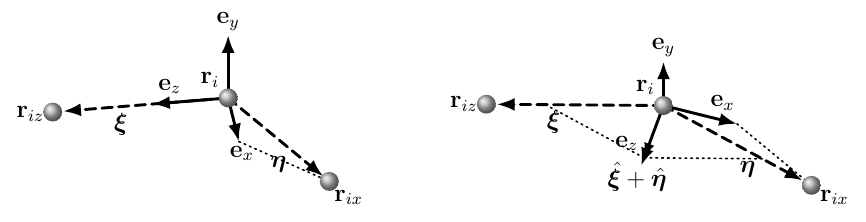}
    \caption{Z-Then-X and Bisector conventions}
    \label{fig:r12}
\end{figure}
    \item in the \textbf{Z-Bisector} convention (see figure \ref{fig:r34}, left panel), the $z$ direction is defined by the $iz$ atom, while the bisector of the angle $ix-i-iy$ is used to identify the $xz$ plane. We therefore put
    \[
    \bu = \bxi, \quad \bv = \frac{\bet}{\eta} + \frac{\bzet}{\zeta}
    \]
    \item Finally, in the \textbf{3-Fold} convention (see figure \ref{fig:r34}, right panel), the $z$ direction is identified as the sum of the vectors pointing from the atom $i$ to the atoms $ix,iy$, and $iz$, and the $xz$ plane by such vector and the one pointing from $i$ to $ix$. Thus, we put
    \[
    \bu = \frac{\bxi}{\xi} + \frac{\bet}{\eta} + \frac{\bzet}{\zeta}, \quad \bv = \bet.
    \]
\end{itemize}
Once again, the relations between $\bu,\bv$ and $\bxi,\bet,\bzet$ involve only one non-trivial operation, that is, normalization.
\subsection{Electrostatic energy and forces}
Let
\begin{equation}
    \label{eq:T}
    T_{ij}^{LM} = T^{ML}_{ji} = \nabla_i^L\nabla_j^M \frac{1}{r_{ij}},\quad i\ne j 
\end{equation}
be the generalized Coulomb tensor, where once again we omit the indices associated with the Cartesian components.
Note that, in the following, Latin indices \(i,j,k,\ldots\) label atoms and are always summed explicitly;
uppercase indices \(L,M,\ldots\) denote multipole rank and are implicitly summed over;
Greek indices \(\alpha,\beta,\gamma,\ldots\) denote Cartesian components and are also implicitly summed when repeated.
The AMOEBA electrostatic energy is defined as follows:
\begin{equation}
    \label{eq:EEle}
    E^{\rm ele} = \frac{1}{2}\sum_{i\ne j}s^m_{ij}\Theta_i^L T^{LM}_{ij} \Theta_j^M
\end{equation}
where $s^m_{ij}$ is a screening parameter that removes unwanted interactions between neighboring atoms according to the AMOEBA conventions. 
It is convenient to introduce here the generalized electrostatic property 
\begin{equation}
    \label{eq:Phi}
    \Phi_i^L(\Theta) = \sum_{j\ne i}s^m_{ij}T_{ij}^{LM}\Theta_j^M
\end{equation}
as the (screened) electrostatic property of order $L$, e.g., the electrostatic potential $V$ ($L=0$), minus the field $\mathbf{E}$ ($L=1$), the field gradient $\mathbf{G}$ ($L=2$) \ldots, where here and in the following we assume that the sum over repeated indices (M) is implicit (Einstein convention) and where we adopt the following convention for the definition of the electrostatic quantities:
\[
\mathbf{E} = -\nabla V, \quad \mathbf{G} = -\nabla \mathbf{E}, \ldots
\]
The electrostatic gradient is obtained by differentiating eq. \ref{eq:EEle} with respect to the position of the $k$-th atom:
\begin{equation}
  \nabla_k E = \Theta_k^L\sum_{j\ne k}s^m_{kj} T_{kj}^{L+1,M}\,\Theta_j^{M}
  + \sum_{i\ne j} s^m_{ij} (\nabla_k\Theta_i^{L})\, T_{ij}^{LM}\, \Theta_j^{M}.
  \label{eq:gradele}
\end{equation}
Eq. \ref{eq:gradele} can be rewritten in a more compact form by exploiting eq. \ref{eq:Phi}:
\begin{equation}
  \nabla_k E = \Theta_k^{L} \Phi_k^{L+1}(\Theta) + \sum_{i}(\nabla_k \Theta_i^{L}) \Phi_i^{L}(\Theta).
  \label{eq:gradeles}
\end{equation}
In eq. \ref{eq:gradele}, we notice that in the second term the derivatives of the multipoles appear. This is due to the dependence of the rotation matrices defined in section \ref{sec:multi} on the coordinates, and needs to be explicitly addressed. 
For dipoles and quadrupoles, we get
\begin{equation}
    \label{eq:ddipdqua}
    \nabla_k d_i = (\nabla_k R_i) d_i^0,\qquad  \nabla_k Q_i = (\nabla_k R_i) Q^0_i R_i^T - Q_i (\nabla_k R_i) R_i^T.
\end{equation}
The derivatives of the rotation matrices will be discussed in section \ref{sec:derrot}.

\subsection{Second derivatives}
By further differentiating eq. \ref{eq:gradele} with respect to the position of the $l$-th atom, and collecting the results in terms of electrostatic properties of (differentiated) multipoles, we get:
\begin{align}
\label{eq:d2Phi}
H_{kl} &= s^m_{kl}(1-\delta_{kl}) \Theta_k^{L} T_{kl}^{L+1,M+1} \Theta_l^{M}
+ \delta_{kl} \Theta_k^{L} \Phi_k^{L+2}(\Theta) \nonumber\\
&\quad + (\nabla_k \Theta_l^{L}) \Phi_l^{L+1}(\Theta)
+ (\nabla_l \Theta_k^{L}) \Phi_k^{L+1}(\Theta) \nonumber\\
&\quad + \Theta_l^{M} \Phi_l^{M+1}(\nabla_k \Theta)
+ \Theta_k^{L} \Phi_k^{L+1}(\nabla_l \Theta) \nonumber\\
&\quad + \sum_i (\nabla_k \nabla_l \Theta_i^{L}) \Phi_i^{L}(\Theta)
+ \sum_i (\nabla_k \Theta_i^{L}) \Phi_i^{L}(\nabla_l \Theta).
\end{align}
The first two terms of eq. \ref{eq:d2Phi} are the standard diagonal and off-diagonal contributions that appear in any electrostatic model, while the remaining six terms all stem from the rotation matrices.
In particular, to evaluate the Hessian, we need to compute the second derivatives of the multipoles. By differentiating eq. \ref{eq:ddipdqua} we get:
\begin{equation}
    \label{eq:d2dip}
    \nabla_l \nabla_k d_i = (\nabla_l \nabla_k R_i) d_i^0
\end{equation}
and
\begin{align}
\label{eq:d2qua}
\nabla_l \nabla_k Q_i &= (\nabla_l \nabla_k R_i) Q_i^0 R_i^{\mathsf T} - Q_i (\nabla_l \nabla_k R_i) R_i^{\mathsf T} \nonumber \\
&\quad - (\nabla_k R_i) Q_i^0 R_i^{\mathsf T} (\nabla_l R_i) R_i^{\mathsf T}
- (\nabla_l R_i) Q_i^0 R_i^{\mathsf T} (\nabla_k R_i) R_i^{\mathsf T} \nonumber \\
&\quad + Q_i (\nabla_k R_i) R_i^{\mathsf T} (\nabla_l R_i) R_i^{\mathsf T}
+ Q_i (\nabla_l R_i) R_i^{\mathsf T} (\nabla_k R_i) R_i^{\mathsf T}.
\end{align}

\subsection{Derivatives of the Rotation Matrices \label{sec:derrot}}
It is convenient to compute the derivatives of the rotation by computing separately the derivatives of the unit vectors $\be_x,\be_y,\be_z$. The definitions given in section \ref{sec:multi} facilitate this calculation, as they allow one to exploit a straightforward chain-rule differentiation, as all the derivatives can be thought as the composition of the derivative of the normalization function and of the orthogonalization one.
Notice also that the derivatives consist of a convention-dependent term (derivatives of the $\bu,\bv$ vectors with respect to the positions of the $i$, $ix$, $iy$, and $iz$ atoms) and a convention independent one (all the other chain-rule terms). For clarity, all the Cartesian indices will be shown explicitly as superscripts and we recall that we use the Einstein convention for repeated indices.
Starting with $\be_z$, differentiating with respect to $r_k$, with $k=i,ix,iy,iz$:
\[
\frac{\partial e_z^\alpha}{\partial r_k^\beta}
=
\frac{\partial e_z^\alpha}{\partial u^\delta}
\frac{\partial u^\delta}{\partial r_k^\beta},
\]
where the derivative of $\be_z$ with respect to $\bu$ is the derivative of the normalization function:
\[
\frac{\partial e_z^\alpha}{\partial u^\delta}
=
\frac{\delta_{\alpha\delta}}{u} - \frac{u^\alpha u^\delta}{u^3}.
\]
The same construction is applied to the other unit vectors and intermediates ($\be_x, \bw, \be_y,\ldots)$. The complete expressions can be found in the supporting information, together 
with the straightforward, but cumbersome, convention-dependent part of the derivatives.

Second derivatives can be obtained using the same procedure.
Starting with $\be_z$, we get
\[
\frac{\partial^2 e_z^\alpha}{\partial r_j^\beta\partial r_k^\gamma}
=
\frac{\partial^2 e_z^\alpha}{\partial u^\delta\partial u^\epsilon}
\frac{\partial u^\delta}{\partial r_j^\beta}
\frac{\partial u^\epsilon}{\partial r_k^\gamma}
+
\frac{\partial e_z^\alpha}{\partial u^\delta}
\frac{\partial^2 u^\delta}{\partial r_j^\beta\partial r_k^\gamma}.
\]
Again, for the sake of compactness, the very cumbersome full expressions of all the intermediates, as well as the expressions of the second derivatives of the other unit vectors and the convention-dependent terms are reported in supporting information. 


\section{Polarization\label{sec:Polar}}
The polarization energy for the AMOEBA force field can be obtained by finding the stationary points of the following Lagrangian\cite{nottoli_2020_generalformulationpolarizable}:
\begin{equation}
    \label{eq:LPol}
    \mathcal{L}(\bmu^d,\bmu^p) = -\frac{1}{2}\langle \bmu^d,\bE^p\rangle + \frac{1}{2}\langle \bmu^p, \bT\bmu^d - \bE^d\rangle
\end{equation}
In eq. \ref{eq:LPol}, $\bmu^d \in \mathbb{R}^{3n}$ collects all the induced dipoles at the polarizable sites. $\bE^d,\bE^p\in \mathbb{R}^{3n}$ collect the values of the so-called direct and polarization fields at the polarizable sites, and $\bT\in\mathbb{R}^{3n\times 3n}$ is the symmetric and positive definite polarization matrix. Finally, $\bmu^p\in\mathbb{R}^{3n}$ is a vector of Lagrange multipliers, that are used to enforce the polarization equations. To define the aforementioned quantities, we need first to introduce the damped electrostatic interaction tensor
\begin{equation}
    \label{eq:Tdamp}
    \cT_{ij}^{LM} = \nabla_i^L\nabla_j^M \frac{\lambda_1(x_{ij})}{r_{ij}},
\end{equation}
where 
\[
\lambda_1(x_{ij}) = 1 - e^{-x_{ij}} + x_{ij}^{1/3}\,\Gamma\!\left(\tfrac{2}{3},x_{ij}\right),
\qquad
x_{ij}=a_{ij}\,\frac{r_{ij}^3}{\sqrt{\alpha_i\alpha_j}}
\]
where $\alpha_i$, $\alpha_j$ are the isotropic atomic polarizabilities and
$a_{ij}$ is the Thole damping parameter of the pair (in AMOEBA, the smaller of
the two atomic values), and $\Gamma$ is the incomplete Gamma function. Note that only derivatives of the damped kernel, involving $\lambda_3$ and higher-order damping functions, are actually needed; see the Supporting Information.
We get:
\[
E^{d}_{i} = - \sum_{j\ne i}s^d_{ij}\cT_{ij}^{1L}\Theta_j^L,\qquad E^{p}_{i} = - \sum_{j\ne i}s^p_{ij}\cT_{ij}^{1L}\Theta_j^L,
\]
where $s^d_{ij}$ and $s^p_{ij}$ are screening factor based on the polarization groups and connectivity, respectively. Finally,
\[
\bT_{ij} = \delta_{ij}\alpha_i^{-1} + (1-\delta_{ij})s^u_{ij}\mathcal{T}^{11}_{ij},
\]
where $\alpha_i$ is the atomic polarizability tensor of atom $i$ and $s^u_{ij}$ is a screening parameter based on the polarization groups. 
The induced dipoles $\bmu^d$ are obtained by making the Lagrangian stationary with respect to the Lagrange multipliers $\bmu^p$:
\begin{equation}
    \label{eq:PolD}
    2\frac{\partial \mathcal{L}}{\partial \bmu^p} = \bT\bmu^d - \bE^d = 0
\end{equation}
The solution $\bar{\bmu}^d$ to the linear system in eq. \ref{eq:PolD} is sufficient to compute the polarization energy
\[
E^{\rm pol} = \mathcal{L}(\bar{\bmu}^d,\bmu^p),
\]
as the term in the Lagrangian that depends on $\bmu^p$ vanishes. The Lagrange multipliers are obtained by making the Lagrangian stationary with respect to $\bmu^d$:
\begin{equation}
    \label{eq:PolP}
    2\frac{\partial \mathcal{L}}{\partial \bmu^d} = \bT\bmu^p - \bE^p = 0
\end{equation}
Again, we call $\bar{\bmu}^p$ the solution to the linear system.
Gradients are obtained by differentiating the Lagrangian with respect to the position of the atoms. As the Lagrangian depends on $\bmu^d$ and $\bmu^p$, that in turn depend parametrically on the positions of all atoms, we will denote the total derivative with the symbol $d$, and the explicit or partial derivative with the usual symbol $\partial$:
\begin{equation}
    \label{eq:dpol}
    \nabla_k E^{\rm pol} = \left . \frac{d\mathcal{L}(\bmu^d,\bmu^p)}{d\br_k} \right |_{\bar{\bmu}^d,\bar{\bmu}^p} = \left .\frac{\partial \mathcal{L}}{\partial \br_k}\right |_{\bar{\bmu}^d,\bar{\bmu}^p} + \left .\frac{\partial \mathcal{L}}{\partial \bmu^d}\frac{d\bmu^d}{d\br_k}\right |_{\bar{\bmu}^d,\bar{\bmu}^p} + \left .\frac{\partial\mathcal{L}}{\partial \bmu^p}\frac{d\bmu^p}{d\br_k}\right |_{\bar{\bmu}^d,\bar{\bmu}^p} = \left .\frac{\partial \mathcal{L}}{\partial \br_k}\right |_{\bar{\bmu}^d,\bar{\bmu}^p}
\end{equation}
where the last equality follows from the fact that the Lagrangian is stationary with respect to the dipoles and Lagrange multipliers at $(\bar{\bmu}^d,\bar{\bmu}^p)$. To simplify the notation, we will drop the ``evaluated at $\bar{\bmu}^d,\bar{\bmu}^p$'' and just assume that, from now on, the dipoles and Lagrange multipliers that appear in the various expressions are the ones that solve eqs. \ref{eq:PolD} and \ref{eq:PolP}.
The explicit derivatives of the polarization Lagrangian can be written compactly after introducing a few auxiliary quantities. Let
\[
G^p_k(\Theta) = \sum_{j\ne k}s^p_{kj}  \cT^{2L}_{kj}\Theta^L_j, \qquad G^d_k(\Theta) = \sum_{j\ne k} s^d_{kj} \cT^{2L}_{kj}\Theta^L_j
\]
\[
\Phi^{L+1,p}_k(\bmu^d) = \sum_{i\ne k} s^p_{ki} \cT^{L+1,1}_{ki} \mu^d_i,\qquad \Phi^{L+1,d}_k(\bmu^p) = \sum_{i\ne k} s^d_{ki} \cT^{L+1,1}_{ki} \mu^p_i
\]
\[
G^u_k(\bmu^d) = \sum_{j\ne k}s^u_{kj}\cT^{21}_{kj}\mu^d_j
\]
we get:
\begin{align}
    \label{eq:dpol3}
     \frac{\partial \mathcal{L}}{\partial \br_k} = & \frac{1}{2}\mu^d_k G^p_k(\Theta) + \frac{1}{2}\mu^p_k G^d_k(\Theta) + \frac{1}{2}\Theta_k^L \left(\Phi_k^{L+1,p}(\bmu^d)+\Phi_k^{L+1,d}(\bmu^p) \right )  \nonumber\\ & + \frac{1}{2}\left (\mu^p_k G_k^u(\bmu^d) + \mu^d_k G_k^u(\bmu^p)\right ) - \frac{1}{2}\left ( \langle \bmu^d, \bE^p(\nabla_k\Theta)\rangle + \langle \bmu^p, \bE^d(\nabla_k\Theta)\rangle\right)
\end{align}
We note once again that in eq. \ref{eq:dpol3} a term appears that stems from the dependence of the multipoles on the atomic positions through the rotation matrices. Note the symmetry of the gradient with respect to the exchange of the $d$ and $p$ labels.
\subsection{Analytical second derivatives}
Second derivatives are obtained by differentiating once more the polarization Lagrangian:
\begin{equation}
    \label{eq:HessPol}
    H_{kl}^{\rm pol} = \frac{d}{d\br_l}\frac{\partial\mathcal{L}}{\partial \br_k} = \frac{\partial^2\mathcal{L}}{\partial \br_k\partial \br_l} + \frac{\partial^2\mathcal{L}}{\partial \br_k\partial \bmu^d}\frac{d\bmu^d}{d\br_l} + \frac{\partial^2\mathcal{L}}{\partial \br_k\partial \bmu^p}\frac{d\bmu^p}{d\br_l} 
\end{equation}
Eq. \ref{eq:HessPol} depends on the differentiated dipoles and Lagrange multipliers, that are therefore required in order to assemble it. 
The explicit contribution is obtained by differentiating Eq. \ref{eq:dpol3} with respect to $r_l$ and collecting equivalent terms. Exploiting the symmetry with respect to the exchange of the \(d\) and \(p\) labels, we obtain
\begin{align}    
    \label{eq:HessPolExpl1}
    \frac{\partial^2\mathcal{L}}{\partial \br_k\partial \br_l} = & \frac{\delta_{kl}}{2} \sum_{j\ne k} \left ( s^p_{kj} \mu^d_k \cT^{3L}_{kj}\Theta^L_j +s^d_{kj} \mu^p_k \cT^{3L}_{kj}\Theta^L_j + s^p_{kj} \Theta_k^L \cT^{L+2,1}_{kj} \mu^d_j + s^d_{kj} \Theta_k^L \cT^{L+2,1}_{kj} \mu^p_j \right ) \nonumber \\
    & + \frac{(1-\delta_{kl})}{2} \left ( s^p_{kl} \mu^d_k \cT^{2,L+1}_{kl}\Theta^L_l + s^d_{kl} \mu^p_k \cT^{2,L+1}_{kl}\Theta^L_l + s^p_{kl} \Theta_k^L \cT^{L+1,2}_{kl} \mu^d_l + s^d_{kl} \Theta_k^L \cT^{L+1,2}_{kl} \mu^p_l \right ) \nonumber\\ & 
    + \frac{1}{2}(\nabla_l\Theta^L_k)\left(\Phi^{L+1,p}_k(\bmu^d)+\Phi^{L+1,d}_k(\bmu^p)\right)
+ \frac{1}{2}(\nabla_k\Theta^L_l)\left(\Phi^{L+1,p}_l(\bmu^d)+\Phi^{L+1,d}_l(\bmu^p)\right) \nonumber \\ &
    + \frac{1}{2}\left ( \sum_{j\ne k} \left ( s^p_{kj} \mu^d_k + s^d_{kj} \mu^p_k\right ) \cT^{2L}_{kj}(\nabla_l \Theta^L_j) + \sum_{j\ne l} \left ( s^p_{lj}\mu^d_l + s^d_{lj}\mu^p_l \right ) \cT^{2L}_{lj} (\nabla_k \Theta^L_j) \right )\nonumber \\ &
    + \frac{1}{2} \sum_{i\ne j} \left ( s^p_{ij}\mu^d_i + s^d_{ij}\mu^p_i \right )\cT^{1L}_{ij} (\nabla_l \nabla_k \Theta_j^L)\nonumber\\ & + \frac{\delta_{kl}}{2}\sum_{j\ne k}s^u_{kj}\left(\mu^p_k\cT^{31}_{kj}\mu^d_j + \mu^d_k\cT^{31}_{kj}\mu^p_j\right)
+ \frac{1-\delta_{kl}}{2}\,s^u_{kl}\left(\mu^p_k\cT^{22}_{kl}\mu^d_l + \mu^d_k\cT^{22}_{kl}\mu^p_l\right).
\end{align}

The other terms of the Hessian depend on the perturbed dipoles and Lagrange multipliers. 
We get the coupled-perturbed induced dipoles equations by differentiating the polarization equations:
\begin{align}
    2\frac{d}{d \br_k}\frac{\partial \mathcal L}{\partial \bmu^p} = &2\frac{\partial^2 \mathcal L}{\partial \br_k \partial \bmu^p} + 2\frac{\partial^2\mathcal{L}}{\partial \bmu^p\partial \bmu^d}\frac{d\bmu^d}{d\br_k} = 2\frac{\partial^2 \mathcal L}{\partial \br_k \partial \bmu^p} + \bT\frac{d\bmu^d}{d\br_k} = 0 \nonumber \\
    2\frac{d}{d \br_k}\frac{\partial \mathcal L}{\partial \bmu^d} = &2\frac{\partial^2 \mathcal L}{\partial \br_k \partial \bmu^d} + 2\frac{\partial^2\mathcal{L}}{\partial \bmu^d\partial \bmu^p}\frac{d\bmu^p}{d\br_k} = 2\frac{\partial^2 \mathcal L}{\partial \br_k \partial \bmu^d} + \bT\frac{d\bmu^p}{d\br_k} = 0
    \label{eq:CPIDimpl}
\end{align}
where 
\[
\frac{\partial^2\mathcal{L}}{\partial \bmu^d\partial \bmu^p} = \frac{1}{2}\bT
\]
and we exploited that 
\[
\frac{\partial^2\mathcal{L}}{\partial \bmu^d\partial \bmu^d} = \frac{\partial^2\mathcal{L}}{\partial \bmu^p\partial \bmu^p} = 0.
\]

The matrix $\bT$ in the CPID equations is the same polarization matrix used to determine the induced dipoles, and to compute the differentiated dipoles and Lagrangians one needs to solve two linear systems for $3N$ right-hand sides, where $N$, the number of atoms, is equal or larger to the number of polarizable sites $n$. 
Comparing eq. \ref{eq:CPIDimpl} with eq. \ref{eq:HessPol}, we note that the perturbed dipoles are contracted with minus one half of the right-hand side of the CPID equations for the Lagrange multipliers and vice versa. Let us thus conclude this section by providing the expressions of such right-hand sides:
\begin{align}
    \frac{\partial^2\mathcal{L}}{\partial \br_k\partial\bmu^d_n} = & \frac{1}{2}\delta_{kn}\sum_{j\ne k} s^p_{kj}\cT^{2L}_{kj}\Theta^L_j +
    \frac{1}{2}(1-\delta_{kn}) s^p_{kn} \Theta^L_k \cT^{L+1,1}_{kn} \nonumber\\ &+ 
    \frac{1}{2}(1-\delta_{kn})s^u_{kn}\,\mu^p_k\cT^{21}_{kn} + \frac{1}{2}\delta_{kn}\,G^u_k(\bmu^p) +
    \frac{1}{2}\sum_{j\ne n}s^p_{nj}\cT^{1L}_{nj}(\nabla_k\Theta^L_j)
\end{align}
and
\begin{align}
    \frac{\partial^2\mathcal{L}}{\partial \br_k\partial\bmu^p_n} = &\frac{1}{2}\delta_{kn}\sum_{j\ne k} s^d_{kj}\cT^{2L}_{kj}\Theta^L_j +
    \frac{1}{2}(1-\delta_{kn}) s^d_{kn} \Theta^L_k \cT^{L+1,1}_{kn} \nonumber\\ & + \frac{1}{2}(1-\delta_{kn})s^u_{kn}\,\mu^d_k\cT^{21}_{kn} + \frac{1}{2}\delta_{kn}\,G^u_k(\bmu^d) + 
    \frac{1}{2}\sum_{j\ne n}s^d_{nj}\cT^{1L}_{nj}(\nabla_k\Theta^L_j)
\end{align}

\subsection{Dipole moment derivatives and IR intensities\label{sec:dipder}}
The implementation of the analytical Hessian gives access to the calculation of Harmonic IR spectra, including the intensities, as the latter can be computed, in the double Harmonic approximation, from the derivatives of the dipole moments with respect to the nuclear coordinates. 
The molecular dipole moment is the derivative of the energy with respect to a uniform external electric field $\mathbf{F}$, evaluated at $\mathbf{F}=0$. The field couples to the permanent multipoles through the term $-\mathbf{F}\cdot\sum_i\left(q_i\br_i + d_i\right)$, while for the polarization it simply adds to both the direct and polarization fields, $\bE^d\to\bE^d+\mathbf{F}$, $\bE^p\to\bE^p+\mathbf{F}$. The relevant portion of the field-augmented polarization Lagrangian therefore reads
\begin{equation}
    \label{eq:LPolF}
    \mathcal{L}(\bmu^d,\bmu^p;\mathbf{F}) \rightarrow -\frac{1}{2}\langle \bmu^d,\bE^p+\mathbf{F}\rangle + \frac{1}{2}\langle \bmu^p, \bT\bmu^d - \bE^d - \mathbf{F}\rangle - \mathbf{F}\cdot\sum_i\left(q_i\br_i + d_i\right),
\end{equation}
where $\mathbf{F}$ is replicated on every polarizable site and, for brevity, we do not report the other terms of eq. \ref{eq:LPol}. As $\mathcal{L}$ is stationary with respect to $\bmu^d$ and $\bmu^p$, only the explicit dependence on $\mathbf{F}$ contributes to its total derivative, and we obtain
\begin{equation}
    \label{eq:dipole}
    \bmu = -\left.\frac{d\mathcal{L}}{d\mathbf{F}}\right|_{\mathbf{F}=0} = \sum_i\left(q_i\br_i + d_i\right) + \frac{1}{2}\sum_{i}\left(\mu^d_i + \mu^p_i\right).
\end{equation}
Quadrupoles and higher multipoles do not contribute to the total dipole. Differentiating once more with respect to the position of atom $k$ we get
\begin{equation}
    \label{eq:ddipole}
    \frac{\partial \mu^\alpha}{\partial r_k^\beta} = q_k\,\delta_{\alpha\beta} + \sum_{j\,:\,k\in\{j,jz,jx,jy\}} \left(\frac{\partial R_j}{\partial r_k^\beta}\, d_j^0\right)^{\alpha} + \frac{1}{2}\sum_{i}\left(\frac{d\mu^{d,\alpha}_i}{dr^\beta_k} + \frac{d\mu^{p,\alpha}_i}{dr^\beta_k}\right),
\end{equation}
where the first term comes from the monopoles, the second from the rotation of the permanent dipoles (eq.~\ref{eq:ddipdqua}), nonzero only for the multipoles whose frame involves atom $k$, and the third from the response of the induced dipoles and of the Lagrange multipliers. Both $d\bmu^d/d\br_k$ and $d\bmu^p/d\br_k$ are needed, and they are exactly the solutions of the CPID equations \ref{eq:CPIDimpl} already required for the polarization Hessian, so no additional linear systems have to be solved.

\section{Bonded and Van der Waals contributions\label{sec:others}}
This section quickly recapitulates the definitions of the main force field contributions to the bonded and Van der Waals energies, and discusses the general strategy used to implement them, as well as their first and second derivatives. 
\subsection{Bonded terms}
AMOEBA, in its various declinations, uses several functional forms to describe bonded interactions. All such forms are simple scalar functions of one or more internal coordinates, which makes their differentiation rather straightforward (see table S2 in the supporting information). 
Let $q$ be such an internal coordinate. Each bonded contribution is a sum over
\emph{terms} $t$ of a given type (bonds, angles, \ldots), each acting on an
ordered tuple of atoms $(a_t,b_t,\ldots)$; we collect their positions in
$\bR_t=(\br_{a_t},\br_{b_t},\ldots)$, so that $q_t\equiv q(\bR_t)$. The internal
coordinates are therefore defined once, as purely geometric functions of a
few positions, labelled by \emph{local} indices $a,b,c,\ldots$:
\begin{itemize}
  \item bond length: $l(\br_a,\br_b)=|\br_a-\br_b|$;
  \item valence angle (vertex $b$):
    $\theta(\br_a,\br_b,\br_c)=\arccos\dfrac{(\br_a-\br_b)\cdot(\br_c-\br_b)}
     {|\br_a-\br_b|\,|\br_c-\br_b|}$;
  \item in-plane angle: $\theta^{\mathrm{ip}}(\br_a,\br_b,\br_c,\br_x)
    =\theta(\br_a,\br_b',\br_c)$, with $\br_b'$ the projection of $\br_b$ onto
    the plane through $\br_a,\br_c,\br_x$;
  \item dihedral angle $\varphi(\br_a,\br_b,\br_c,\br_d)$, i.e.\ the angle
    between the normals $(\br_a-\br_b)\times(\br_b-\br_c)$ and
    $(\br_b-\br_c)\times(\br_c-\br_d)$;
  \item out-of-plane angle $\chi(\br_a,\br_b,\br_c,\br_d)$ of $\br_a-\br_d$
    with respect to the plane $abc$;
  \item $\pi$-torsion angle $\varpi(\br_a,\ldots,\br_f)$: the dihedral around
    $a$--$b$ between $\mathbf n_1=(\br_d-\br_b)\times(\br_c-\br_b)$ and
    $\mathbf n_2=(\br_f-\br_a)\times(\br_e-\br_a)$, with c, d bonded to a and e, f bonded to b.
\end{itemize}
In what follows, whenever the derivation concerns a single generic term, the
index $t$ is dropped and $a,b,c,\ldots$ denote its atoms.

For a term depending on $M$ internal coordinates $q_1,\ldots,q_M$ (in most
cases $M=1$; $M>1$ for the coupling terms) we get
\begin{equation}
    \label{eq:gradU}
  \frac{\partial U}{\partial\br_a}=\sum_m\frac{\partial U}{\partial q_m}
  \frac{\partial q_m}{\partial\br_a},
\end{equation}
\begin{equation}
    \label{eq:HessU}
  \frac{\partial^2 U}{\partial\br_a\partial\br_b}
  =\sum_{m,n}\frac{\partial^2 U}{\partial q_m\partial q_n}
   \frac{\partial q_m}{\partial\br_a}\Bigl(\frac{\partial q_n}{\partial\br_b}\Bigr)^{\!T}
  +\sum_m\frac{\partial U}{\partial q_m}\frac{\partial^2 q_m}{\partial\br_a\partial\br_b}.
\end{equation}
The bonded terms used in the various force fields of the AMOEBA family are reported in table \ref{tab:term-usage}.
\begin{table}[htbp]
\centering
\footnotesize
\renewcommand{\arraystretch}{1.5}
\begin{tabular}{@{}p{2.3cm} p{6.1cm} p{4.6cm} p{2.6cm}@{}}
\toprule
\textbf{Term} & \textbf{Energy expression} & \textbf{Internal coordinates} & \textbf{Used in} \\
\midrule
Bond stretch
  & $\displaystyle\sum_t k_t\,\Delta l_t^2\bigl(1+\kappa^{l}_3\Delta l_t+\kappa^{l}_4\Delta l_t^2\bigr)$
  & $\Delta l_t=l(\bR_t)-l_t^0$
  & all \\
Urey--Bradley
  & $\displaystyle\sum_t k_t\,\Delta u_t^2\bigl(1+\kappa^{u}_3\Delta u_t+\kappa^{u}_4\Delta u_t^2\bigr)$
  & $\Delta u_t=l(\bR_t)-u_t^0$ (1--3 pair)
  & all (water H--H only) \\
Angle bending
  & $\displaystyle\sum_t k_t\,\Delta\theta_t^2\Bigl(1+\textstyle\sum_{p=3}^{6}\kappa^{\theta}_p\Delta\theta_t^{\,p-2}\Bigr)$
  & $\Delta\theta_t=\theta(\bR_t)-\theta_t^0$, or $\theta^{\mathrm{ip}}(\bR_t)-\theta_t^0$ for trigonal centers
  & all \\
Stretch--bend
  & $\displaystyle\sum_t\bigl(k_{t,1}\Delta l_{t,1}+k_{t,2}\Delta l_{t,2}\bigr)\Delta\theta_t$
  & $\Delta l_{t,1}=l(\br_a,\br_b)-l^0_{t,1}$, $\Delta l_{t,2}=l(\br_b,\br_c)-l^0_{t,2}$,
    $\Delta\theta_t=\theta(\br_a,\br_b,\br_c)-\theta_t^0$
  & all \\
Out-of-plane bend
  & $\displaystyle\sum_t k_t\,\chi_t^2\Bigl(1+\textstyle\sum_{p=3}^{6}\kappa^{\chi}_p\chi_t^{\,p-2}\Bigr)$
  & $\chi_t=\chi(\bR_t)$
  & all \\
$\pi$-torsion
  & $\displaystyle\sum_t k_t\bigl(1-\cos2\varpi_t\bigr)$
  & $\varpi_t=\varpi(\bR_t)$
  & all \\
Torsion
  & $\displaystyle\sum_t\sum_{n=1}^{6}V_{t,n}\bigl[1+\cos(n\varphi_t-\delta_{t,n})\bigr]$
  & $\varphi_t=\varphi(\bR_t)$
  & all \\
Angle--torsion
  & $\displaystyle\sum_t\sum_{m=1}^{2}\sum_{n=1}^{3}K_{t,mn}\bigl[1+\cos(n\varphi_t-\delta_{t,n})\bigr]\Delta\theta_{t,m}$
  & $\varphi_t=\varphi(\bR_t)$, $\Delta\theta_{t,m}=\theta(\bR_{t,m})-\theta^0_{t,m}$
  & \texttt{amoebabio18}, \texttt{amoebanuc17} \\
Stretch--torsion
  & $\displaystyle\sum_t\sum_{m=1}^{3}\sum_{n=1}^{3}K_{t,mn}\bigl[1+\cos(n\varphi_t-\delta_{t,n})\bigr]\Delta l_{t,m}$
  & $\varphi_t=\varphi(\bR_t)$, $\Delta l_{t,m}=l(\bR_{t,m})-l^0_{t,m}$
  & \texttt{amoebabio18}, \texttt{amoebanuc17} \\
Torsion--torsion
  & $\displaystyle\sum_t V_t(\varphi_{t,1},\varphi_{t,2})$ (bicubic spline)
  & $\varphi_{t,1}=\varphi(\br_a,\br_b,\br_c,\br_d)$, $\varphi_{t,2}=\varphi(\br_b,\br_c,\br_d,\br_e)$
  & \texttt{amoebabio09}, \texttt{amoebabio18}, \texttt{amoebapro04}, \texttt{amoebapro13} \\
\bottomrule
\end{tabular}
\caption{Bonded terms of the AMOEBA force fields. Each sum runs over the terms
$t$ of the given type, $\bR_t$ collecting the positions of the atoms
$a,b,c,\ldots$ of term $t$; for coupling terms, $\bR_{t,m}$ denotes the atoms of
the $m$-th angle (bond) coupled to the torsion. $k_t$, $K_{t,mn}$, $V_{t,n}$ and
the reference values are term-specific parameters, whereas the anharmonic
coefficients $\kappa_p$ are global for each term type. The torsional phases
$\delta_{t,n}$ are either $0$ or $\pi$.}
\label{tab:term-usage}
\end{table}

The first and second derivatives of all the terms in table~\ref{tab:term-usage}
follow from eqs.~\ref{eq:gradU}--\ref{eq:HessU} and require only the Jacobians
and Hessians of the six internal coordinates defined above, which are reported
in the Supporting Information.  We note that the dihedral
and $\pi$-torsion angles are conventionally computed from their cosine, through
an $\arccos$ function, which makes the expressions for their derivatives an
indeterminate form $0/0$ at exactly planar geometries. As the angle is a smooth
function of the positions, this singularity is only apparent: we avoid it by
computing the angles through a two-argument arctangent, whose derivatives are
regular everywhere.\cite{Blondel1996} Furthermore, the torsion--torsion
energy is obtained by bicubic interpolation of a map tabulated on a regular
grid in the $(\varphi_1,\varphi_2)$ plane. The interpolant is a cubic
polynomial within each rectangle of such grid, and is continuous with its
first derivatives across the rectangles' edges, but not with its second
derivatives. The energy and the gradient are therefore smooth, and the
stationary points are well defined, whereas the Hessian jumps when one of the
two torsions crosses a grid line. For a geometry lying within a grid rectangle,
which is in practice almost always the case, the Hessian is
exact and well defined; however, finite-difference validations should avoid
geometries close to the grid lines.

\subsection{Van der Waals interactions}
\label{sec:vdw}
The van der Waals (dispersion--repulsion) energy is a sum of screened pair
contributions,
\begin{equation}
  E^{\mathrm{vdW}} = \sum_{i<j} s^{v}_{ij}\,\epsilon_{ij}\,
  V\!\left(\frac{r_{ij}}{r^0_{ij}}\right),
  \qquad
  V(\rho) = \left(\frac{1.07}{\rho+0.07}\right)^{7}
            \left(\frac{1.12}{\rho^{7}+0.12}-2\right),
  \label{eq:vdw}
\end{equation}
i.e., Halgren's buffered 14--7 potential\cite{Halgren1992,Qi2016}, where $s^{v}_{ij}$ is the AMOEBA
connectivity-based screening factor (zero for 1--2 and 1--3 pairs). The
pair parameters are obtained from atomic ones through the following rules:
\[
r^0_{ij}=\frac{(r_i^0)^3+(r_j^0)^3}{(r_i^0)^2+(r_j^0)^2}, \quad \epsilon_{ij}=4\frac{\epsilon_i\epsilon_j}{(\sqrt{\epsilon_i}+\sqrt{\epsilon_j})^2}
\]
unless pair-specific values are provided. A peculiarity of the AMOEBA force field is that, for hydrogen atoms, the
interaction site is not the nucleus but a point displaced along the bond
towards the heavy atom $\nu(i)$ the hydrogen is bonded to:
\begin{equation}
  \mathbf{c}_i = f_i\,\br_i + (1-f_i)\,\br_{\nu(i)},
  \label{eq:vdw-center}
\end{equation}
where $f_i$ is a reduction factor (for all the other atoms, $f_i=1$ and
$\mathbf{c}_i=\br_i$), and eq.~\ref{eq:vdw} is evaluated using
$r_{ij}=|\mathbf{c}_i-\mathbf{c}_j|$. Despite this slight complication, the
van der Waals energy remains a function of the distances $r_{ij}$ only, and,
as the interaction sites are linear functions of the atomic positions with
constant coefficients, its derivatives are obtained by a straightforward
application of the chain rule, as illustrated in the Supporting Information
for the bonded terms.

\section{Implementation\label{sec:impl}}
All contributions to the AMOEBA Hessian have been implemented in the
open-source library \textsc{OpenMMPol}.\cite{bondanza2024openmmpol} Part of the implementation was
carried out with the assistance of an AI coding agent\cite{Xia2025} (Claude Code,
Anthropic, with Claude Opus models).\cite{anthropic2026Opus55} The
electrostatic contributions, including the derivatives of the rotation
matrices and all the required interaction kernels, were implemented by the
author. The polarization contributions were implemented jointly, with the
agent assembling, following the equations derived in this work, terms that
were already available in different parts of the code. The bonded and van
der Waals contributions were implemented by the agent, under the
supervision of the author. The agent was also used to extensively comment and document the code.
All the contributions were validated against finite differences of the analytical gradients, and the author takes full responsibility for the code and the results.

The implementation of AMOEBA second derivatives is mostly straightforward, if not very cumbersome. Only two parts of the implementation deserve a more detailed description: the calculation of the rotation matrices and their derivatives, and the solution to the coupled-perturbed induced dipoles equations. 

The rotation matrices and their first and second derivatives are computed
by a single routine, whose structure is briefly outlined in the following, 
as it makes the implementation of the Hessian contributions largely independent 
of the rotation convention. 
Given the connecting vectors $\bxi$, $\bet$ and
$\bzet$, each convention is fully specified by the two vectors $\bu$ and
$\bv$ that define the $xz$ plane (Section~2.1). The unit vectors are then
obtained through a fixed chain of three elementary operations, namely
normalization, Gram--Schmidt orthogonalization and vector product,
\[
  (\bxi,\bet,\bzet)\;\to\;(\bu,\bv)\;\to\;\be_z\;\to\;\bw\;\to\;\be_x
  \;\to\;\be_y ,
\]
each of which has simple, convention-independent first and second
derivatives (see the Supporting Information). The only convention-dependent
quantities are therefore the first and second derivatives of $\bu$ and
$\bv$ with respect to the atomic positions, which are either trivial (see table S1 in the supporting information) or,
when $\bu$ or $\bv$ involve normalized vectors, are themselves obtained by
the chain rule through the derivatives of the normalization. The derivatives
of the rotation matrix are then assembled by propagating, along the chain,
the value, the Jacobian and the second-derivative tensor of each
intermediate quantity. 
The derivatives of the multipoles follow then from eqs. \ref{eq:ddipdqua}, \ref{eq:d2dip}, and \ref{eq:d2qua}. 
An interesting consequence of this implementation choice is that adding a new
rotation matrix convention only requires the definition of $\bu$ and $\bv$ and their
derivatives: all other terms are inherited transparently from the present implementation. 
Since each rotation matrix depends on the positions of at most four atoms, the cost
of this step is negligible.

The solution of the CPID equations is the most expensive step in the
computation of the AMOEBA Hessian, as it requires solving two
$3n\times 3n$ linear systems, $n$ being the number of polarizable sites,
for $3N$ right-hand sides each. While for the polarization equations an
iterative solver quickly becomes advantageous with respect to dense linear
algebra, the large number of right-hand sides calls for a different
strategy. With a standard iterative solver, each matrix-vector product
costs about $18n^2$ flops, so that, for $n\simeq N$, the total cost is
about $108\,n_{\mathrm{it}}N^3$ flops, $n_{\mathrm{it}}$ being the number of
iterations, which is of the order of 10 in practice. A dense solver, based
on the Cholesky factorization of the polarization matrix followed by the
solution of the triangular systems, has the same cubic scaling, but costs
only about $1.3\times10^2N^3$ flops, the cost being dominated by the
triangular solves, and exploits highly efficient level~3 BLAS and LAPACK
routines.

An iterative solver becomes thus competitive only if combined with a fast
summation technique, such as the Fast Multipole Method\cite{FMM,Caprasecca_JCTC_FMM,Lipparini2019} (FMM), for the
matrix-vector products. This would reduce the overall scaling to
$\mathcal O(N^2)$, but with a significantly larger prefactor. Moreover, in
this work we compute the full Hessian, for instance to obtain harmonic
frequencies. This requires storing a $3N\times3N$ matrix and diagonalizing
it, at a cost that scales as $\mathcal O(N^3)$. As $n\le N$, the
polarization matrix is never larger than the Hessian, and its
factorization never more expensive than the Hessian's diagonalization:
whenever the full Hessian is needed, the direct solution of the CPID
equations is therefore not the bottleneck. We thus compute the Cholesky
factorization of the polarization matrix with LAPACK's \texttt{DPOTRF}
routine, and use \texttt{DPOTRS} to solve for all the $6N$ right-hand
sides.

The situation is different when the Hessian is used to guide a geometry
optimization towards a saddle point, a fundamental step in the study of
reactivity. In this case, the quantity of interest is not the Hessian
itself, but its product with a given vector. As the right-hand sides of
the CPID equations depend linearly on the perturbation, they can be
contracted with the vector before solving, so that only one pair of CPID
equations needs to be solved per vector. An iterative solver then becomes
competitive again: the investigation of an optimal strategy is deferred to
future work, where the present approach will be extended to reactivity.

\section{Numerical results\label{sec:numer}}
In this section, we present numerical results to validate the implementation of the AMOEBA analytical Hessian. We begin by comparing analytical and numerical derivatives, as implemented in \textsc{OpenMMPol}\cite{openmmpolgithub,bondanza2024openmmpol}. To test the code, we use a small tetrapeptide (Ac-(Ala)$_3$-NMA) that is present among the examples of the Tinker molecular simulations code (file \textsc{alatet.xyz}). The AMOEBABIO18 force field was employed. After optimizing its geometry using Tinker's \textsc{minimize} program to the default tolerance (0.01 kcal/mol/\AA{} root mean square gradient per atom), we computed the Hessian with the new code and as finite differences of the analytical gradients, using central differences, with a finite step $h=10^{-4}$\AA{}, and using an exact (within numerical precision) solution for the polarization equations obtained with Cholesky decomposition and backsubstitution (using LAPACK's \texttt{DPOTRF} and \texttt{DPOTRS}). We compute the second derivatives of the individual components of the energy, and compare the numerical and analytical hessians term by term. The results are given in table \ref{tab:alatet_hessian_fd}.
\begin{table}[htbp]
  \centering
  \small
  \setlength{\tabcolsep}{4pt}
  \caption{Analytical Hessian of alanine tetrapeptide (42 atoms, AMOEBA) compared,
  contribution by contribution, with central finite differences
  ($h = 10^{-4}$~\AA) of the analytical gradients. Induced dipoles are computed by
  direct (Cholesky) solution in both calculations. All quantities in kcal\,mol$^{-1}$\,\AA$^{-2}$,
  except the relative maximum error (max error$/\max|H|$), which is dimensionless; errors are taken over all
  $126 \times 126$ Hessian elements.}
  \label{tab:alatet_hessian_fd}
  \begin{tabular}{lcccc}
    \toprule
    Contribution & $\max|H|$ & RMS error & Max error & Rel.\ max error \\
    \midrule
    Bond stretching & $1.50\times 10^{3}$ & $9.43\times 10^{-7}$ & $1.61\times 10^{-5}$ & $1.07\times 10^{-8}$ \\
    Angle bending & $5.00\times 10^{2}$ & $3.44\times 10^{-8}$ & $5.17\times 10^{-7}$ & $1.03\times 10^{-9}$ \\
    Stretch--bend & $8.83\times 10^{1}$ & $7.12\times 10^{-9}$ & $2.08\times 10^{-7}$ & $2.35\times 10^{-9}$ \\
    Out-of-plane bending & $1.95\times 10^{2}$ & $1.06\times 10^{-8}$ & $2.61\times 10^{-7}$ & $1.34\times 10^{-9}$ \\
    $\pi$-torsion & $7.03\times 10^{0}$ & $3.87\times 10^{-10}$ & $7.27\times 10^{-9}$ & $1.03\times 10^{-9}$ \\
    Torsion & $4.59\times 10^{1}$ & $2.01\times 10^{-8}$ & $6.89\times 10^{-7}$ & $1.50\times 10^{-8}$ \\
    \textbf{Total bonded} & $1.86\times 10^{3}$ & $9.41\times 10^{-7}$ & $1.60\times 10^{-5}$ & $8.58\times 10^{-9}$ \\
    \midrule
    Van der Waals & $6.16\times 10^{1}$ & $6.46\times 10^{-9}$ & $2.97\times 10^{-7}$ & $4.83\times 10^{-9}$ \\
    Fixed multipoles & $9.57\times 10^{0}$ & $2.72\times 10^{-9}$ & $9.72\times 10^{-8}$ & $1.02\times 10^{-8}$ \\
    Polarization & $1.58\times 10^{1}$ & $1.89\times 10^{-9}$ & $7.04\times 10^{-8}$ & $4.45\times 10^{-9}$ \\
    \textbf{Total electrostatics} & $2.16\times 10^{1}$ & $3.83\times 10^{-9}$ & $1.09\times 10^{-7}$ & $5.04\times 10^{-9}$ \\
    \midrule
    \textbf{Total Hessian} & $1.89\times 10^{3}$ & $9.42\times 10^{-7}$ & $1.61\times 10^{-5}$ & $8.52\times 10^{-9}$ \\
    \bottomrule
  \end{tabular}
\end{table}
All the errors are small and correspond to what is expected for central differences: the comparison shows that each term has been implemented correctly. We note that the other bonded terms in the AMOEBA force field are not present for the chosen molecule with AMOEBABIO18, and have been separately validated with finite differences on arbitrary geometries. 

To further confirm the correctness of the implementation, we compare the analytical values computed with \textsc{OpenMMPol} with the ones computed using Tinker with the same geometry. Tinker computes the multipolar electrostatics and polarization Hessians via finite differences and all other terms analytically. For this comparison, we used a version of Tinker including a correction to the numerical multipole Hessian (\texttt{empole2}), where pairs of sites whose local frames share the displaced atom were counted twice.\cite{tinker_issue188} 
To make the comparison as accurate as possible, we use a very tight ($10^{-10}$) convergence threshold for the iterative polarization solver. The frequencies obtained with either code are reported in table S3 of the supporting information. Tinker's computed frequencies match OpenMMPol ones at every printed digit (3 decimal digits in Tinker), confirming once again the correctness of the implementation. 

\begin{figure}
    \centering
    \includegraphics[width=0.9\linewidth]{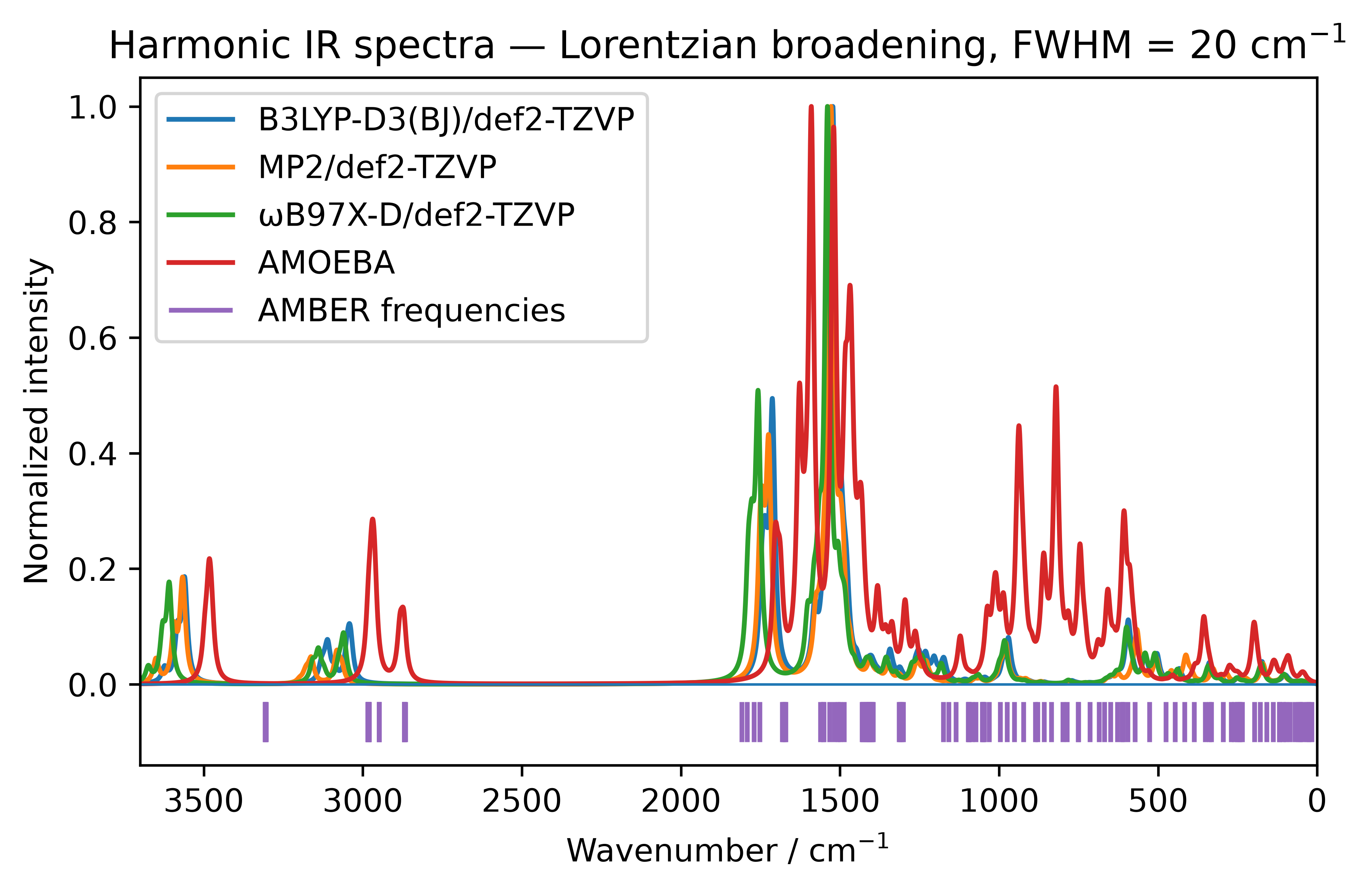}
    \caption{Harmonic IR spectra of the Ac-(Ala)$_3$-NMA tetrapeptide computed at different QM levels of theory and using the AMOEBABIO18 and AMBER99 force fields. A Lorentzian broadening with FWHM of 20 cm$^{-1}$ was applied. Each spectrum is normalized to its most intense peak to facilitate the comparison.}
    \label{fig:fullIR}
\end{figure}

\begin{figure}
    \centering
    \includegraphics[width=0.9\linewidth]{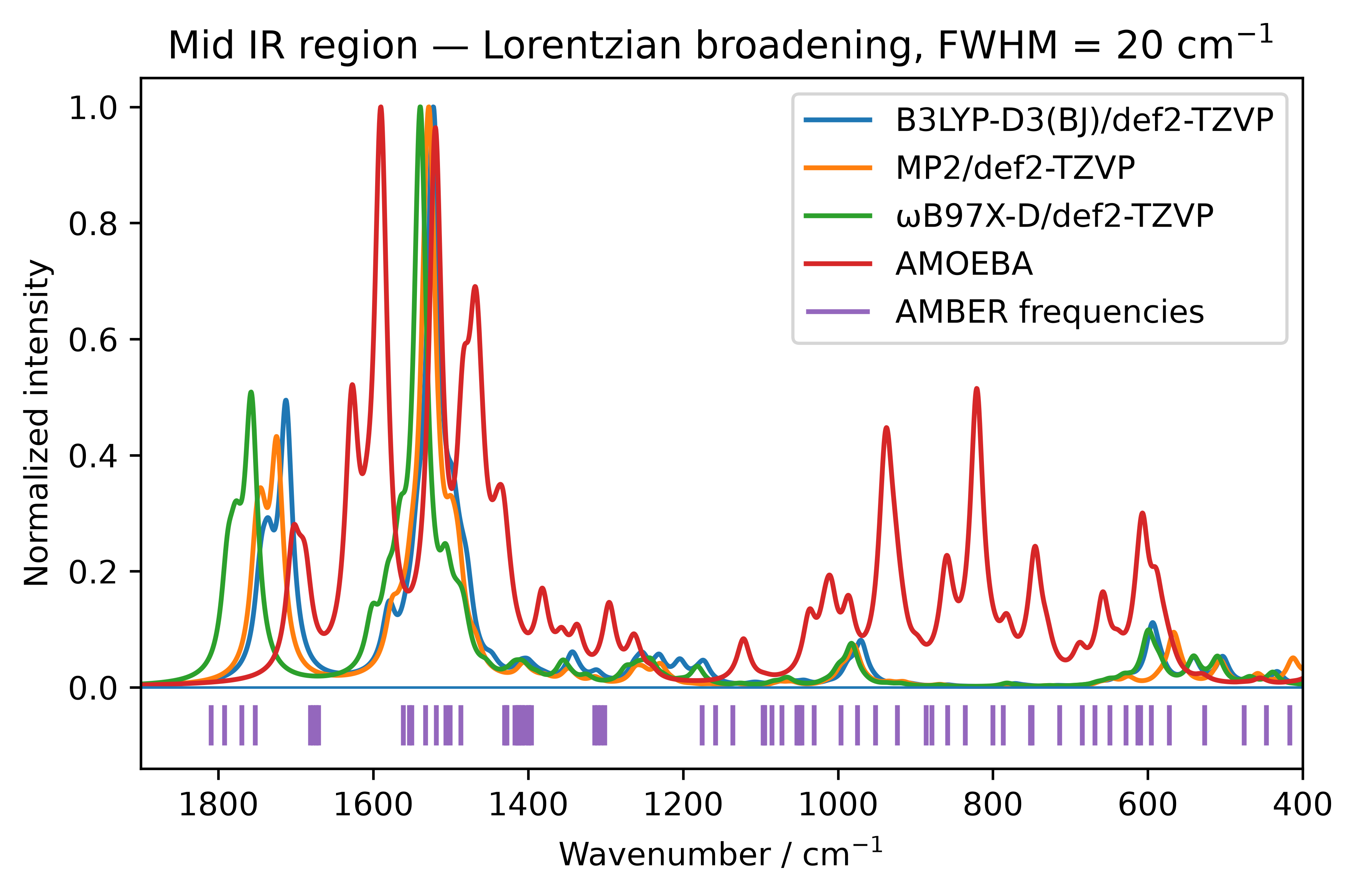}
    \caption{Zoom on the mid-IR (400--1900cm$^{-1}$) harmonic IR spectra of the Ac-(Ala)$_3$-NMA tetrapeptide computed at different QM levels of theory and using the AMOEBABIO18 and AMBER99 force fields. Each spectrum is normalized to its most intense peak to facilitate the comparison.}
    \label{fig:fingerprint}
\end{figure}

To conclude this section, we compare the IR harmonic spectrum obtained with AMOEBA to the same computed with a non-polarizable force field (AMBER99\cite{amber99}), and with quantum mechanical calculations using the B3LYP\cite{B3LYP} (augmented with Grimme's D3 empirical dispersion\cite{Grimme2010_D3,Grimme2011_D3BJ} using the Becke-Johnson damping\cite{BeckeJohnson2005_damping}) and $\omega$B97X-D\cite{wB97X-D} density functional theory (DFT) functionals and M\o{}ller-Plesset second-order perturbation theory\cite{MP2} (MP2), using the frozen-core approximation, all in conjunction with the def2-TZVP basis set\cite{Weigend2005}. All QM calculations have been performed with Gaussian 16\cite{g16}. The AMBER frequencies have been computed using Tinker\cite{Tinker}, which does not provide intensities: only a stick spectrum is therefore shown.
The harmonic spectra simulated applying a Lorentzian broadening with FWHM of 20 cm$^{-1}$ are reported in Figure \ref{fig:fullIR}.
A zoom on the mid-IR region (400--1900cm$^{-1}$) is reported in Figure \ref{fig:fingerprint}.
To compare the normal modes, that are obtained at the equilibrium geometries for each method, we used MP2 as a QM reference, given that all QM methods provide consistent results, and rotated the MP2 geometry to match the MM ones. The modes were then matched by looking at their overlap (figure S1 in the Supporting information). All the details, including the Jupyter Notebook used for the analysis that was prepared with the help of an AI (Claude, model Opus 5.5\cite{anthropic2026Opus55}), are provided in the SI.

Before discussing the results, it is necessary to say that neither the AMBER nor the AMOEBA force fields were parametrized to reproduce the harmonic IR spectra of isolated molecules. In other words, there is no reason to expect a good agreement between the classical and QM calculations. The aim of the comparison is therefore not to evaluate whether AMOEBA can be used to predict infrared spectra, but whether AMOEBA gives a reasonable local description of the potential energy surface curvature, as it would be required for a multiscale reactivity calculation, where the reactive portion of the system is anyways described using quantum mechanics. 

Keeping this in mind, we note immediately that the region between 600 and 1000 wavenumbers show the largest disagreement in terms of intensities, with AMOEBA predicting several intense transitions and every QM method giving a virtually transparent spectrum. Looking at the frequencies (see table S4 and figure S1 in the supporting information ), one can infer that both force fields overestimate the frequency of the out-of-plane N-H wagging (amide V), which may be due to the fact that the amide hydrogen, in condensed phase, is usually hydrogen bonded, and thus more rigid than in gas phase. Given that the force fields are typically trained to reproduce condensed phase data, this may explain the discrepancy between AMOEBA and the QM methods. 
\begin{table}[htbp]
\centering
\caption{Harmonic frequencies (cm$^{-1}$) of the amide bands of the alanine
tetrapeptide computed with AMOEBA, AMBER and at the QM level (def2-TZVP basis
set). For each band, the range spanned by the corresponding normal modes and
the intensity-weighted band center are reported. $I_\mathrm{I}/I_\mathrm{II}$
is the ratio between the total IR intensities of the amide I and amide II
bands. IR intensities are not available for AMBER.}
\label{tab:amide_bands}
\begin{tabular}{lcccccc}
\toprule
 & \multicolumn{2}{c}{Amide I} & \multicolumn{2}{c}{Amide II} & & Amide A \\
\cmidrule(lr){2-3}\cmidrule(lr){4-5}\cmidrule(lr){7-7}
Method & range & center & range & center & $I_\mathrm{I}/I_\mathrm{II}$ & range \\
\midrule
AMOEBA           & 1687--1704 & 1697 & 1520--1628 & 1570 & 0.16 & 3475--3496 \\
AMBER            & 1671--1681 & --   & 1753--1809 & --   & --   & 3304--3307 \\
B3LYP-D3(BJ)     & 1712--1745 & 1723 & 1522--1580 & 1530 & 0.62 & 3559--3623 \\
$\omega$B97X-D   & 1757--1788 & 1767 & 1539--1601 & 1550 & 0.59 & 3607--3674 \\
MP2              & 1724--1751 & 1735 & 1527--1576 & 1534 & 0.58 & 3564--3650 \\
\bottomrule
\end{tabular}
\end{table}

To compare the spectra in the region of the amide bands, the normal modes
were assigned by projecting the Cartesian displacements of each mode onto the
internal coordinates of the four amide groups of the peptide, namely the C=O
and C--N stretchings, the N--H stretching, and the in-plane N--H bending. A
mode was assigned to the amide I band if dominated by the C=O stretching, to
the amide II band if dominated by the in-plane N--H bending with a
non-negligible C--N stretching and a small C=O stretching component, and to the
amide A band if dominated by the N--H stretching. For all methods, this
procedure identifies four amide I and four amide A modes, one per amide group,
and four or five amide II modes, whose number depends on the mixing with the
methyl deformations. The results are summarized in
Table~\ref{tab:amide_bands}.

The three QM methods provide a consistent picture: the amide I band lies
between 1710 and 1790~cm$^{-1}$, the amide II band between 1520 and
1600~cm$^{-1}$, and the amide I band carries about 60\% of the intensity of
the amide II band. AMOEBA places the amide I band between 1687 and
1704~cm$^{-1}$, 25--40~cm$^{-1}$ below the B3LYP and MP2 results, which is a
remarkably good agreement for a force field that was not parametrized to
reproduce vibrational spectra. However, the amide I band is almost silent in
the AMOEBA spectrum, its intensity being only 16\% of the amide II one. The
amide II band is instead blue-shifted by about 30--40~cm$^{-1}$ with respect to
the QM results, and spread over about 110~cm$^{-1}$, so that the two most
intense peaks of the AMOEBA spectrum, at 1590 and 1627~cm$^{-1}$, belong to
the amide II band, and not to the amide I one. The analysis of the normal
modes also shows that the AMOEBA amide I modes are significantly more mixed
than the QM ones, with larger contributions of the C--N stretching and of the
N--H bending, which may contribute to their low intensity. Finally, the
amide A band is red-shifted by 80--130~cm$^{-1}$ with respect to the QM
results.
AMBER places the amide I band between 1671 and 1681~cm$^{-1}$, about
50--60~cm$^{-1}$ below MP2, with modes that are as mixed as the AMOEBA ones.
The amide II band, while well defined, is strongly blue-shifted, to
1753--1809~cm$^{-1}$, about 230~cm$^{-1}$ above the QM results, so that the
order of the amide I and II bands is inverted with respect to all the other
methods. The amide A band is also strongly red-shifted, to about
3305~cm$^{-1}$, 250--350~cm$^{-1}$ below the QM results.

\section{Conclusions and outlook}
We have presented, to the best of our knowledge, the first derivation and
implementation of analytical second derivatives for the AMOEBA polarizable
force field and, more generally, for induced point dipole models with
distributed multipolar electrostatics. 
Analytical second derivatives of the induction energy for a system of
polarizable point charges were derived by \'Angy\'an and coworkers\cite{Angyan1990}
and are available in CHARMM for the PIPF model. Furthermore, analytical Hessians for
the fluctuating charges model have been derived by the author and coworkers\cite{Lipparini2011}.
To the best of our knowledge, however, no analytical Hessian has been reported for induced dipole models based on distributed multipoles, such as AMOEBA, where the dependence of the
local frames on the geometry gives rise to additional contributions.

The implementation, available in the open-source
\textsc{OpenMMPol} library, has been extensively validated against finite
differences and against Tinker, the reference code for the AMOEBA force
field. A comparison of the harmonic spectrum of a small peptide with QM
results shows that AMOEBA provides a reasonable description of the local
curvature of the potential energy surface, with the notable exception of the
N--H out-of-plane wagging modes, which are too stiff, as in the
non-polarizable AMBER force field.

This work paves the way to the calculation of full polarizable QM/MM
Hessians, which can in turn be used for transition state optimizations and
characterizations in reactivity studies. Formulating and implementing the full
QM/AMOEBA Hessian with respect to both QM and MM atoms is therefore the
natural and forthcoming extension of this work.
From an algorithmic point of view, an efficient strategy for the solution of
the CPID equations remains to be devised. The problem is uncommon, as the
number of right-hand sides is at least as large as the dimension of the
linear system, and the optimal strategy is therefore non-trivial. Preliminary
attempts at combining the fast multipole method with a block preconditioned
conjugate gradient solver have given encouraging, but not yet competitive,
results. As discussed above, when the Hessian is only used to aid the search
for minima and saddle points, the full matrix is not required, but only its
product with a given vector. In this case, only one pair of CPID equations
needs to be solved per vector, so that existing iterative strategies based on
the FMM become directly applicable.

\begin{acknowledgement}
The author acknowledges financial support from Gaussian, inc. 

AI assistance (Claude, model Opus 5.5, Anthropic) was used for several tasks
related to coding, data analysis, and writing. As disclosed in the main text,
the agentic tool Claude Code was used to assist the implementation of the
polarization energy derivatives, to carry out, under the author's supervision,
the implementation of the bonded and van der Waals contributions to the
Hessian, and to comment the code. Claude also derived and numerically verified
the expressions for the first and second derivatives of the internal
coordinates, prepared the figures illustrating the local frame conventions starting from hand-crafted ones,
and wrote the Jupyter notebook used to align the geometries, match the normal
modes, and assign the amide bands. Finally, Claude assisted with the
literature search, with drafting and editing parts of the text, and with the
notation used for the bonded terms.
The author supervised every interaction and verified every output, and takes full responsibility for the
content of the manuscript and of the code.
\end{acknowledgement}

\begin{suppinfo}
Complete expressions of the second derivatives of the electrostatic, polarization, and bonded energy terms, including useful intermediates and the full chain derivatives for the rotation matrices. Comparison of analytical and numerical frequencies, and list of all frequencies and intensities for the tetrapeptide at the various levels of theory. Details on the normal mode analysis.
The optimized geometries of the tetrapeptide at the various levels of theory used, as well as the notebook used for the analysis of the outputs, are provided as machine readable files.
\end{suppinfo}

\section*{Data Availability}
The data underlying this study are available in the published article and its Supporting Information.
\bibliography{biblio_merged}

\end{document}